\PassOptionsToPackage{unicode}{hyperref}
\PassOptionsToPackage{hyphens}{url}
\documentclass[
]{article}
\usepackage{xcolor}
\usepackage{amsmath,amssymb}
\usepackage{iftex}
\ifPDFTeX
  \usepackage[T1]{fontenc}
  \usepackage[utf8]{inputenc}
  \usepackage{textcomp} 
\else 
  \usepackage{unicode-math} 
  \defaultfontfeatures{Scale=MatchLowercase}
  \defaultfontfeatures[\rmfamily]{Ligatures=TeX,Scale=1}
\fi
\usepackage{lmodern}
\ifPDFTeX\else
\fi
\IfFileExists{upquote.sty}{\usepackage{upquote}}{}
\IfFileExists{microtype.sty}{
  \usepackage[]{microtype}
  \UseMicrotypeSet[protrusion]{basicmath} 
}{}
\makeatletter
\@ifundefined{KOMAClassName}{
  \IfFileExists{parskip.sty}{%
    \usepackage{parskip}
  }{
    \setlength{\parindent}{0pt}
    \setlength{\parskip}{6pt plus 2pt minus 1pt}}
}{
  \KOMAoptions{parskip=half}}
\makeatother
\usepackage{longtable,booktabs,array}
\usepackage{multirow}
\usepackage{calc} 
\usepackage{etoolbox}
\makeatletter
\patchcmd\longtable{\par}{\if@noskipsec\mbox{}\fi\par}{}{}
\makeatother
\IfFileExists{footnotehyper.sty}{\usepackage{footnotehyper}}{\usepackage{footnote}}
\makesavenoteenv{longtable}
\usepackage{graphicx}
\makeatletter
\newsavebox\pandoc@box
\newcommand*\pandocbounded[1]{
  \sbox\pandoc@box{#1}%
  \Gscale@div\@tempa{\textheight}{\dimexpr\ht\pandoc@box+\dp\pandoc@box\relax}%
  \Gscale@div\@tempb{\linewidth}{\wd\pandoc@box}%
  \ifdim\@tempb\p@<\@tempa\p@\let\@tempa\@tempb\fi
  \ifdim\@tempa\p@<\p@\scalebox{\@tempa}{\usebox\pandoc@box}%
  \else\usebox{\pandoc@box}%
  \fi%
}
\def\fps@figure{htbp}
\makeatother
\usepackage{bookmark}
\IfFileExists{xurl.sty}{\usepackage{xurl}}{} 
\hypersetup{
  hidelinks,
  pdfcreator={LaTeX via pandoc}}

\author{}
\date{}

\begin{document}

\textbf{User Satisfaction with a Production-Grade Generative AI Copilot
in Well Construction: Evidence from a PLS-SEM Field Study}

Claudio Benevenuto de Campos Lima\textsuperscript{1,2}, Antorweep
Chakravorty\textsuperscript{2}, Arild Normann Nystad\textsuperscript{2},
Diogo Melo Paes\textsuperscript{1}, Marcelo Nogueira
Grimberg\textsuperscript{1}, Vitor Brandão Sabbagh\textsuperscript{1},
Anderson Rapello dos Santos\textsuperscript{1}, Antonio Carlos da
Silva\textsuperscript{1} and Claudia Evelyn Escobar
Montecino\textsuperscript{1}

\textsuperscript{1} Petrobras - Rio de Janeiro - Brazil

\textsuperscript{2} University of Stavanger (UiS) - Stavanger - Norway

\textbf{Abstract.} This paper presents a field-based, cross-sectional
statistical evaluation of user satisfaction with Cortex, a generative AI
copilot deployed in well construction activities at Petrobras. Although
large language models and retrieval-augmented generation (RAG)
architectures are expanding in industrial environments, empirical
evidence regarding the factors associated with user satisfaction in
production-grade enterprise settings remains limited. Based on a
structured survey of actual users, the study evaluates a structural
model examining the relationships among prior use of AI tools, AI
literacy, usability, response quality, benefits, and overall
satisfaction. The analysis was conducted using partial least squares
structural equation modeling (PLS-SEM), including measurement model
assessment and bootstrapping with 5000 resamples. The measurement model
demonstrated adequate internal consistency, convergent validity, and
discriminant validity. In the structural model, eight of thirteen
hypothesized relationships were supported. The strongest direct
relationship was observed between response quality and perceived
benefits (β = 0.619; p \textless{} 0.001), while perceived benefits
showed the strongest direct association with satisfaction (β = 0.394; p
\textless{} 0.001). Usability also exhibited substantial total
associations with both benefits and overall satisfaction through
indirect pathways. The model accounted for 71.6\% of the variance in
satisfaction (R² = 0.716) and demonstrated substantial in-sample
predictive relevance (Q² = 0.696). The findings suggest that
satisfaction is less associated with prior AI exposure and more with how
usability and response quality translate into perceived gains in daily
work. The study contributes to the literature on generative AI adoption
in industrial contexts and provides implications for training, system
design, and governance.


\begin{enumerate}
\def\labelenumi{\arabic{enumi}.}
\item
  Introduction
\end{enumerate}

Generative artificial intelligence (GenAI) is increasingly being adopted
by organizations to support knowledge-intensive activities,
decision-making, and operational problem-solving. These technologies
have transformed how organizations access, interpret, and apply
knowledge, particularly in environments where technical information and
specialized expertise are critical resources for operational performance
{[}1{]}. Among these technologies, AI copilots represent a promising
approach by combining natural language interaction with organizational
knowledge sources, enabling more efficient access to information and
supporting complex tasks.

In safety-critical and knowledge-intensive industries, such as oil and
gas, the value of AI copilots extends beyond technical performance. In
well construction, operational decisions rely on distributed technical
knowledge, historical information, operational standards, and expert
experience. In this context, AI copilots can contribute to improving
knowledge accessibility and supporting decision-making processes in
environments characterized by complexity, uncertainty, and significant
operational consequences {[}2, 3{]}. However, the value of these systems
depends not only on their technological capabilities but also on how
users perceive, interpret, and integrate these tools into their work
practices.

Despite advances in enterprise systems based on generative AI, there are
still limitations in understanding the factors associated with user
satisfaction following the deployment of these systems in real
organizational environments. Recent studies have primarily focused on
technical architecture, proof-of-concept implementations, and
performance evaluations, while empirical evidence regarding
user-centered outcomes remains limited {[}4-7{]}. This gap is relevant
because technically advanced systems may fail to generate sustainable
value if users do not perceive them as useful, understandable, and
applicable to their work contexts.

Furthermore, traditional technology acceptance models, although
fundamental for explaining the adoption of digital systems {[}8, 9{]},
do not fully capture the challenges introduced by generative AI, such as
the need for AI literacy, evaluation of generated responses, and
effective interaction with the system. Recent evidence indicates that
individual factors and perceived system characteristics jointly
influence how users evaluate AI-based tools {[}10, 11{]}.

To address this gap, this study investigates the factors influencing
user satisfaction with Cortex, a production-grade generative AI copilot
developed to support knowledge retrieval and decision-making in well
construction operations at Petrobras. Cortex assists users in tasks such
as retrieving lessons learned from previous wells, locating operational
standards and internal procedures, identifying safety and environmental
guidelines, supporting engineering planning and technical
problem-solving, and synthesizing information scattered across reports,
technical documents, and historical records. Grounded in the
knowledge-based view, socio-technical theory, and technology acceptance
research, this study proposes and empirically tests a model that
integrates prior AI use, AI literacy, perceived usability, perceived
response quality, perceived benefits, and overall user satisfaction.

This paper makes two main contributions. First, it extends the emerging
literature on generative AI copilots by providing empirical evidence
from oil well construction, an industrial, knowledge-intensive, and
safety-critical context that remains largely unexplored. Specifically,
it examines the relative associations among prior AI use, AI literacy,
perceived usability, response quality, perceived benefits, and overall
satisfaction, distinguishing their direct and indirect relationships
within a comprehensive structural model {[}11{]}. Second, the findings
offer practical guidance for the design and deployment of enterprise AI
copilots by identifying the system and user experience factors most
strongly associated with user satisfaction and the integration of AI
into daily operational workflows {[}1{]}.

\begin{enumerate}
\def\labelenumi{\arabic{enumi}.}
\setcounter{enumi}{1}
\item
  Theoretical Framework and Research Hypotheses
\end{enumerate}

The conceptual foundation of this study combines complementary
perspectives from the knowledge-based view, socio-technical thinking,
and technology acceptance research. The combination is appropriate
because generative AI copilots operate simultaneously as knowledge
infrastructures, technological artifacts, organizational mediators, and
decision-support mechanisms {[}1, 9, 12{]}.

From the knowledge-based view, organizational performance depends on the
ability to create, store, access, integrate, and apply knowledge under
concrete operational circumstances. In well construction, relevant
knowledge is distributed across formal documents, legacy reports,
operational histories, standards, lessons learned, and tacit expert
practice {[}1, 13{]}. The organizational challenge is not only to
possess those knowledge assets, but to make them actionable in real
time. A copilot such as Cortex may therefore be interpreted as a
knowledge-access amplifier: it can reduce search effort, compress
time-to-insight, and make explicit knowledge more readily available to
specialists under operational constraints.

The socio-technical perspective adds that system value is never purely
technical. Outcomes emerge from the alignment between the artifact, work
routines, governance arrangements, data quality, user roles, trust
mechanisms, and organizational culture. A technologically powerful
copilot may still underperform if it is poorly integrated into work
practices or if users cannot interpret and validate its outputs.
Likewise, the presence of traceability features may enhance trust, but
only if those features are salient, understandable, and usable within
real operational workflows. Thus, a meaningful analysis of user
satisfaction must recognize that enterprise copilots succeed through
socio-technical fit rather than technical capability alone {[}12{]}.

Technology acceptance models, particularly TAM and UTAUT, provide a
strong baseline for understanding these issues. Ease of use and
performance expectancy remain central constructs, and it is reasonable
to expect that they will influence how users evaluate a new enterprise
technology. However, generative AI copilots introduce additional layers
that are not fully captured by classical acceptance formulations. Users
are not only interacting with an interface; they are also interpreting
machine-generated language, judging the reliability of retrieved
evidence, assessing the relevance of citations, and learning the
conversational logic required to formulate effective prompts {[}14{]}.

This is why AI literacy is especially relevant in this context. AI
literacy, understood as the user's capacity to understand in practical
terms how AI-based systems work, what their limitations are, and how to
use them responsibly, may influence several downstream outcomes. A user
who understands that a RAG system depends on the knowledge bases
retrieved, that generative systems can produce plausible but incomplete
outputs, and that response quality depends partly on the formulation of
the query is likely to interact with the system more effectively than a
user who treats it as a black box. Prior experience with public AI tools
may also matter here, not because it automatically creates satisfaction,
but because it creates a repertoire of interaction patterns that may be
transferred to a new system {[}10, 11{]}.

The high-reliability literature further broadens the interpretive
framework. In safety-critical domains, good decisions are not only fast,
but well grounded, traceable, and robust to error. High-reliability
organizing depends on sensitivity to weak signals, disciplined attention
to standards, and the capacity to learn from previous events. A
well-designed AI copilot can contribute positively by surfacing relevant
sources and compressing access time to knowledge. Yet it may also
introduce risks if users over-trust fluent responses or assume that
cited information automatically guarantees contextual correctness. As a
result, user satisfaction in this setting cannot be interpreted as a
purely psychological preference; it should be viewed as a
socio-cognitive judgment about usefulness, trustworthiness, and
practical support under operational conditions {[}3, 14{]}.

Bringing these perspectives together, the study proposes that
satisfaction with Cortex emerges through a sequence of relationships
among six central constructs. The first is use of other AI tools, which
represents prior familiarity with systems such as ChatGPT, Gemini,
Microsoft Copilot, or internal AI tools. The second is AI literacy,
reflecting the user's understanding of AI functioning, limitations, and
failure modes. The third is perceived usability, referring to ease of
interaction, interface fluency, and responsiveness. The fourth is
perceived response quality, reflecting clarity, adequacy, traceability,
and usefulness of answers. The fifth is perceived benefits, which
captures whether users recognize concrete improvements in their work.
The sixth is overall satisfaction, understood as the user's final
evaluative judgment about the quality and usefulness of the system {[}8,
10{]}.

The proposed model specifies a sequence of theoretically grounded
associations among prior AI use, AI literacy, usability, perceived
response quality, perceived benefits, and overall satisfaction. Rather
than operating independently, these constructs are expected to be
associated with one another through a sequence of direct and indirect
relationships. Based on this theoretical integration, thirteen
structural relationships were evaluated. Twelve paths correspond to the
original conceptual model, and one additional direct path from prior AI
use to Overall Satisfaction was tested to assess whether prior
familiarity with AI exhibits a residual direct association with
satisfaction beyond the model\textquotesingle s mediated relationships.

H1: Use of other AI tools is positively associated with AI literacy.

H2: Use of other AI tools is positively associated with perceived
usability.

H3: Use of other AI tools is positively associated with overall
satisfaction with Cortex.

H4: AI literacy is positively associated with perceived usability.

H5: AI literacy is positively associated with perceived response
quality.

H6: AI literacy is positively associated with perceived Benefits.

H7: AI literacy is positively associated with overall satisfaction with
Cortex.

H8: Usability is positively associated with perceived response quality.

H9: Usability is positively associated with perceived Benefits.

H10: Usability is positively associated with overall satisfaction with
Cortex.

H11: Response quality is positively associated with perceived Benefits.

H12: Response quality is positively associated with overall
satisfaction.

H13: Perceived Benefits are positively associated with overall
satisfaction with Cortex.

\begin{enumerate}
\def\labelenumi{\arabic{enumi}.}
\setcounter{enumi}{2}
\item
  Method
\end{enumerate}

The study adopts a quantitative and cross-sectional research design
based on a structured survey administered to actual users of Cortex. The
study population comprised Petrobras employees who interacted with the
platform between October 2024 and March 2026. The initial user base
comprised 1286 individuals, but this number was refined to 1255 after
excluding non-interactive chats and users classified as developers,
whose interaction with the platform was primarily related to testing
rather than operational use. This decision was made to ensure alignment
between the sample and the target population of operational users,
thereby improving the representativeness of the collected data and
supporting the external validity of the findings {[}15{]}.

Data were collected through a Microsoft Forms questionnaire distributed
by e-mail to the entire eligible user population. This procedure yielded
172 valid responses, corresponding to a response rate of approximately
13.7\%. Such rates are commonly observed in voluntary organizational
surveys involving internal corporate audiences {[}16, 17{]}. Moreover,
methodological research indicates that response rates alone are not
reliable indicators of non-response bias, as the magnitude of bias
depends primarily on differences between respondents and non-respondents
rather than on the response rate itself {[}18, 19{]}.

To evaluate the potential implications of the response rate on data
quality, a non-response bias assessment was conducted by comparing the
demographic profile of the respondents with the known characteristics of
the eligible user population. This approach follows established
recommendations for assessing potential non-response bias when
population-level information is available.

The results indicate a close alignment across the dimensions examined,
including gender distribution (population: 92\% male, 8\% female;
sample: 90\% male, 10\% female) and work regime (population: 69\%
administrative, 31\% offshore platform; sample: 69.4\% administrative,
30.5\% offshore platform).

A similar alignment was observed in professional tenure (population:
mean 12 years 5 months, median 14 years 8 months; sample: mean 12 years
9 months, median 14 years 8 months), suggesting that respondents are
representative of the broader user population with respect to
accumulated organizational experience.

Given the high degree of convergence observed across gender, work
regime, and professional tenure, the available evidence suggests a
limited risk of substantial non-response bias, although such bias cannot
be completely ruled out. Overall, the similarity between the respondent
group and the eligible population supports the representativeness of the
sample and indicates that non-response is unlikely to have materially
affected the study\textquotesingle s findings.

The adequacy of the sample size for Partial Least Squares Structural
Equation Modeling (PLS-SEM) was assessed through an a priori statistical
power analysis {[}15{]}. The analysis was conducted using G*Power
version 3.1.9.7 {[}20{]} and was based on the endogenous construct
receiving the largest number of direct structural predictors in the
proposed model. Assuming a medium effect size (\(f^{2} = 0.15\)), a
significance level of 5\% (\(\alpha = \ 0.05\)), a statistical power
(\(1\  - \ \beta = \ 0.95\)) of 0.95, and five predictors, the analysis
indicated a minimum required sample size of 138 observations. The final
sample of 172 valid responses exceeds this threshold by approximately
25\%, indicating adequate statistical power to detect meaningful
structural relationships and supporting the robustness of the PLS-SEM
estimates.

The questionnaire included both closed Likert-scale items organized into
reflective latent constructs and open-ended questions. The instrument
covered use of other AI tools, AI literacy, usability, response quality,
perceived benefits, and overall evaluation. To reduce evaluation
apprehension, participants were informed that the questionnaire was
intended to evaluate the system rather than their individual performance
and that there were no correct or incorrect answers. In addition, the
instrument incorporated both positively and negatively framed
evaluations and allowed respondents to report limitations, negative
experiences, and suggestions for improvement. Completion time data
revealed a median of approximately 7 minutes, which is considered the
more representative median for this instrument, as the mean
(\textasciitilde40 minutes) was substantially inflated by a small number
of extreme values, most likely cases in which the form was left open and
completed later. This pattern is consistent with the known behavior of
web-based survey tools, where idle sessions are registered as active
completion time {[}21{]}. The median completion time is notably shorter
than the 20--25 minutes reported in comparable PLS-SEM studies on AI
chatbot adoption {[}11{]}, which is consistent with the predominantly
closed-ended structure of the Likert-scale items and the fact that
open-ended responses, while present, were optional. Although the
questionnaire was not anonymous, this was considered methodologically
justified because user characterization and interaction history were
already available in the broader research database, enabling integration
of declared perceptions with behavioral records in future research
phases.

The use of reflective constructs is consistent with the objective of
measuring latent dimensions of user experience that cannot be observed
directly. Grouping individual items into constructs reduces sensitivity
to idiosyncratic item-level error and provides a more stable
representation of broader perceptions. This is especially useful in
organizational studies dealing with emerging technologies, where
constructs such as trust, usability, or benefit realization are not
adequately captured by single indicators {[}15, 22{]}.

The choice of partial least squares structural equation modeling
(PLS-SEM) follows the predictive and exploratory orientation of the
study. PLS-SEM is well suited for models with multiple latent constructs
and complex mediated relationships, particularly when the aim is to
explain variance in target outcomes and when theoretical consolidation
is still evolving. Specifically, the method excels at decomposing
structural pathways, allowing for the simultaneous estimation and
statistical validation of both direct and indirect relationships within
a unified systemic network {[}15, 23{]}. It is also appropriate for
applied organizational research and is widely used in technology
adoption studies, including recent analyses of AI chatbots and digital
assistants {[}11, 15{]}.

The empirical analysis followed the standard two-stage logic recommended
for reflective PLS-SEM models. First, the measurement model was assessed
through internal consistency, convergent validity, and discriminant
validity. Internal consistency was evaluated using Cronbach's alpha and
composite reliability (CR). Convergent validity was inspected through
standardized loadings and average variance extracted (AVE). Discriminant
validity was assessed through the Fornell-Larcker Criterion and
heterotrait-monotrait ratio (HTMT). Second, the structural model was
evaluated by assessing lateral collinearity among the predictor
constructs using the variance inflation factor (VIF), followed by
bootstrapping with 5,000 resamples to estimate path coefficients, their
statistical significance (p-values), coefficients of determination (R²),
effect sizes (f²), and predictive relevance (Q²) {[}15, 24{]}.

As a decision rule, the analysis followed the criteria commonly
recommended in the PLS-SEM literature. Composite reliability and
Cronbach's alpha values close to or above 0.70 were treated as
acceptable, considering the exploratory nature of the study. AVE values
above 0.50 and loadings above conventional thresholds were used as
indicators of convergent validity, while HTMT values below 0.85 were
taken as evidence that the constructs captured distinct conceptual
domains. For the structural model, statistical significance was
evaluated at conventional levels, but emphasis was also placed on
substantive interpretation through effect sizes and explained variance
{[}15, 22, 24{]}.

The analysis was implemented in Python 3.14 using the Partial Least
Squares Path Modeling package (PLSPM, version 0.5.7) for PLS-SEM
estimation. This choice provides transparency and reproducibility while
allowing iterative refinement of the model, as all analytical steps,
from indicator loading estimation to bootstrapping and path coefficient
computation, are fully scriptable and auditable. In studies on
enterprise AI adoption, such flexibility is valuable because it enables
the researcher to refine the model without losing control over the
analytical logic and to report both the measurement and structural
dimensions of the findings with precision {[}15{]}. The complete
analysis scripts are available at reasonable request.

\begin{enumerate}
\def\labelenumi{\arabic{enumi}.}
\setcounter{enumi}{3}
\item
  Results

  \begin{enumerate}
  \def\labelenumii{\arabic{enumii}.}
  \item
    Measurement model evaluation
  \end{enumerate}
\end{enumerate}

The evaluation instrument consisted of 27 items (Q1--Q27) grouped into
six categories: Use of AI, AI Literacy, Usability, Response Quality,
Benefits, and Overall Satisfaction, as shown in Table 1. The measurement
model was iteratively refined until acceptable levels of internal
consistency, convergent validity, and discriminant validity were
achieved, following the two-stage approach recommended for reflective
PLS-SEM models {[}15{]}. During the refinement process, four indicators
were removed from the model: Q4, Q11, Q14, and Q15. These items
presented low standardized factor loadings and their retention was found
to negatively affect composite reliability and AVE values of their
respective constructs. Their exclusion therefore improved the overall
psychometric quality of the measurement model without compromising
construct coverage.

It should be noted that items Q16, Q21, Q22, Q23, Q24, and Q27 were not
formulated as Likert-scale items and were therefore excluded from the
quantitative measurement model. These items consist of open-ended and
categorical questions designed to capture narrative accounts of use
cases, perceived limitations, and suggestions for improvement. Although
beyond the scope of the present structural analysis, they constitute a
rich qualitative dataset that will serve as the empirical foundation for
designing the semi-structured interview guide in the forthcoming
qualitative phase of this research program.

The construct Use of AI retained three indicators with loadings of 0.79,
0.78, and 0.73, composite reliability of 0.81, Cronbach's alpha of 0.65,
and AVE of 0.59. Although alpha was slightly below the conventional
benchmark of 0.70, the construct remained acceptable in the context of
an exploratory and applied study, particularly because composite
reliability and AVE were both adequate. The construct AI Literacy
retained two indicators with loadings of 0.69 and 0.95, CR of 0.87,
alpha of 0.71, and AVE of 0.76, indicating strong convergence. Usability
showed a particularly robust profile, with loadings of 0.77, 0.89, and
0.90, CR of 0.89, alpha of 0.82, and AVE of 0.73. Response Quality also
performed well, with loadings of 0.89, 0.78, and 0.79, CR of 0.87, alpha
of 0.77, and AVE of 0.68. Finally, Benefits was the strongest construct
in the measurement model, with five indicators, loadings between 0.79
and 0.90, composite reliability (CR) of 0.93, Cronbach's alpha of 0.91,
and average variance extracted (AVE) of 0.73 {[}22, 25{]}. The primary
endogenous construct, Overall Satisfaction, was operationalized as a
single-item measure. The use of single indicators for global, concrete,
and unambiguous constructs is recognized in the literature, particularly
for summary evaluations such as overall satisfaction, where the
potential loss of information relative to multi-item scales is often
minimal {[}26{]}.

This approach aligns with the perspective that "doubly concrete"
constructs, those involving a clearly defined object and attribute, can
be validly measured with a single item {[}27{]}. Overall satisfaction
with a specific system fits this definition, as respondents can readily
interpret both the target object and its evaluative dimension.
Consistent with prior research, such measures maintain strong predictive
validity while reducing respondent burden {[}28{]}. In PLS-SEM,
single-item endogenous constructs are acceptable when capturing holistic
evaluations, and traditional reliability metrics (e.g., CR and AVE) are
not applicable, as they are mathematically fixed at 1.00 {[}15, 29{]}.

Discriminant validity was supported by HTMT and the Fornell-Larcker
criterion. All HTMT values were below 0.85; the highest were Response
Quality-Benefits (0.77), Response Quality-Satisfaction (0.77), and
Benefits-Satisfaction (0.75). These associations are expected in the
mediated model but do not~indicate~construct overlap {[}15, 24{]}.

The Fornell-Larcker results in Table 3 provide the same conclusion: each
construct\textquotesingle s square root of AVE exceeds its correlations
with the other constructs. Thus, the measurement model provides an
adequate basis for structural interpretation.~

Taken together, these results~indicate~that the measurement model is
sufficiently robust to support structural interpretation. The constructs
are internally coherent and empirically distinguishable, providing a
solid basis for examining the paths that explain overall satisfaction
{[}15, 30{]}.

\textbf{Table 1.} Structural reliability and convergent validity.

{\def\LTcaptype{none} 
\begin{longtable}[]{@{}
  >{\raggedright\arraybackslash}p{(\linewidth - 10\tabcolsep) * \real{0.2045}}
  >{\centering\arraybackslash}p{(\linewidth - 10\tabcolsep) * \real{0.1332}}
  >{\centering\arraybackslash}p{(\linewidth - 10\tabcolsep) * \real{0.1724}}
  >{\centering\arraybackslash}p{(\linewidth - 10\tabcolsep) * \real{0.1633}}
  >{\centering\arraybackslash}p{(\linewidth - 10\tabcolsep) * \real{0.1633}}
  >{\centering\arraybackslash}p{(\linewidth - 10\tabcolsep) * \real{0.1633}}@{}}
\toprule\noalign{}
\begin{minipage}[b]{\linewidth}\raggedright
Construct
\end{minipage} & \begin{minipage}[b]{\linewidth}\centering
Item
\end{minipage} & \begin{minipage}[b]{\linewidth}\centering
Loading
\end{minipage} & \begin{minipage}[b]{\linewidth}\centering
CR
\end{minipage} & \begin{minipage}[b]{\linewidth}\centering
Alpha
\end{minipage} & \begin{minipage}[b]{\linewidth}\centering
AVE
\end{minipage} \\
\midrule\noalign{}
\endhead
\bottomrule\noalign{}
\endlastfoot
\multirow{3}{=}{Use of AI} & Q1 & 0.79 &
\multirow{3}{=}{\centering\arraybackslash 0.81} &
\multirow{3}{=}{\centering\arraybackslash 0.65} &
\multirow{3}{=}{\centering\arraybackslash 0.59} \\
& Q2 & 0.78 \\
& Q3 & 0.73 \\
\multirow{2}{=}{AI Literacy} & Q5 & 0.69 &
\multirow{2}{=}{\centering\arraybackslash 0.87} &
\multirow{2}{=}{\centering\arraybackslash 0.71} &
\multirow{2}{=}{\centering\arraybackslash 0.76} \\
& Q6 & 0.95 \\
\multirow{3}{=}{Usability} & Q7 & 0.77 &
\multirow{3}{=}{\centering\arraybackslash 0.89} &
\multirow{3}{=}{\centering\arraybackslash 0.82} &
\multirow{3}{=}{\centering\arraybackslash 0.73} \\
& Q8 & 0.89 \\
& Q9 & 0.90 \\
\multirow{3}{=}{Response Quality} & Q10 & 0.89 &
\multirow{3}{=}{\centering\arraybackslash 0.87} &
\multirow{3}{=}{\centering\arraybackslash 0.77} &
\multirow{3}{=}{\centering\arraybackslash 0.68} \\
& Q12 & 0.78 \\
& Q13 & 0.79 \\
\multirow{5}{=}{Benefits} & Q17 & 0.88 &
\multirow{5}{=}{\centering\arraybackslash 0.93} &
\multirow{5}{=}{\centering\arraybackslash 0.91} &
\multirow{5}{=}{\centering\arraybackslash 0.73} \\
& Q18 & 0.90 \\
& Q19 & 0.81 \\
& Q20 & 0.79 \\
& Q26 & 0.88 \\
Overall

Satisfaction & Q25 & 1 & 1 & - & 1 \\
\end{longtable}
}

\textbf{Table 2.} Discriminant validity (HTMT).

{\def\LTcaptype{none} 
\begin{longtable}[]{@{}
  >{\raggedright\arraybackslash}p{(\linewidth - 12\tabcolsep) * \real{0.2237}}
  >{\centering\arraybackslash}p{(\linewidth - 12\tabcolsep) * \real{0.1207}}
  >{\centering\arraybackslash}p{(\linewidth - 12\tabcolsep) * \real{0.1208}}
  >{\centering\arraybackslash}p{(\linewidth - 12\tabcolsep) * \real{0.1207}}
  >{\centering\arraybackslash}p{(\linewidth - 12\tabcolsep) * \real{0.1380}}
  >{\centering\arraybackslash}p{(\linewidth - 12\tabcolsep) * \real{0.1207}}
  >{\centering\arraybackslash}p{(\linewidth - 12\tabcolsep) * \real{0.1553}}@{}}
\toprule\noalign{}
\begin{minipage}[b]{\linewidth}\raggedright
Construct
\end{minipage} & \begin{minipage}[b]{\linewidth}\centering
Use of

AI
\end{minipage} & \begin{minipage}[b]{\linewidth}\centering
AI

Literacy
\end{minipage} & \begin{minipage}[b]{\linewidth}\centering
Usability
\end{minipage} & \begin{minipage}[b]{\linewidth}\centering
Response

Quality
\end{minipage} & \begin{minipage}[b]{\linewidth}\centering
Benefits
\end{minipage} & \begin{minipage}[b]{\linewidth}\centering
Overall

Satisfaction
\end{minipage} \\
\midrule\noalign{}
\endhead
\bottomrule\noalign{}
\endlastfoot
Use of AI & - & & & & & \\
AI Literacy & 0.58 & - & & & & \\
Usability & 0.13 & 0.27 & - & & & \\
Response Quality & 0.18 & 0.22 & 0.65 & - & & \\
Benefits & 0.19 & 0.19 & 0.61 & 0.77 & - & \\
Overall Satisfaction & 0.17 & 0.28 & 0.73 & 0.77 & 0.75 & - \\
\end{longtable}
}

\textbf{Table 3.} Discriminant validity Fornell--Larcker.

{\def\LTcaptype{none} 
\begin{longtable}[]{@{}
  >{\raggedright\arraybackslash}p{(\linewidth - 12\tabcolsep) * \real{0.2237}}
  >{\centering\arraybackslash}p{(\linewidth - 12\tabcolsep) * \real{0.1207}}
  >{\centering\arraybackslash}p{(\linewidth - 12\tabcolsep) * \real{0.1208}}
  >{\centering\arraybackslash}p{(\linewidth - 12\tabcolsep) * \real{0.1207}}
  >{\centering\arraybackslash}p{(\linewidth - 12\tabcolsep) * \real{0.1380}}
  >{\centering\arraybackslash}p{(\linewidth - 12\tabcolsep) * \real{0.1207}}
  >{\centering\arraybackslash}p{(\linewidth - 12\tabcolsep) * \real{0.1553}}@{}}
\toprule\noalign{}
\begin{minipage}[b]{\linewidth}\raggedright
Construct
\end{minipage} & \begin{minipage}[b]{\linewidth}\centering
Use of

AI
\end{minipage} & \begin{minipage}[b]{\linewidth}\centering
AI

Literacy
\end{minipage} & \begin{minipage}[b]{\linewidth}\centering
Usability
\end{minipage} & \begin{minipage}[b]{\linewidth}\centering
Response

Quality
\end{minipage} & \begin{minipage}[b]{\linewidth}\centering
Benefits
\end{minipage} & \begin{minipage}[b]{\linewidth}\centering
Overall

Satisfaction
\end{minipage} \\
\midrule\noalign{}
\endhead
\bottomrule\noalign{}
\endlastfoot
Use of AI & 0.77 & & & & & \\
AI Literacy & 0.38 & 0.87 & & & & \\
Usability & 0.08 & 0.21 & 0.85 & & & \\
Response Quality & 0.13 & 0.19 & 0.53 & 0.82 & & \\
Benefits & 0.12 & 0.15 & 0.52 & 0.65 & 0.85 & \\
Overall Satisfaction & 0.14 & 0.24 & 0.66 & 0.69 & 0.72 & 1 \\
\end{longtable}
}

\begin{enumerate}
\def\labelenumi{\arabic{enumi}.}
\setcounter{enumi}{1}
\item
  Structural model evaluation
\end{enumerate}

The structural model assessment began by evaluating common method bias
using the full collinearity variance inflation factor (VIF) {[}31{]}. As
shown in Table 4, all VIF values were below the recommended threshold of
3.3, indicating no evidence of substantial common method bias according
to this diagnostic. Nevertheless, because the data were collected from a
single, non-anonymous, self-reported source, the results should be
interpreted with appropriate caution. Subsequently, the structural model
was evaluated using bootstrapping with 5,000 resamples, following
established recommendations for PLS-SEM. This procedure enabled the
assessment of the statistical significance of the path coefficients
while also supporting the evaluation of the model's explanatory and
predictive performance. The comprehensive results for the hypothesized
path coefficients and their respective significance levels are presented
in Fig. 1 and Table 4. Of the thirteen hypothesized relationships, eight
were statistically significant at the 5\% level, whereas five were not
{[}15{]}.

The results indicate a sequential pattern linking prior AI experience,
AI literacy, usability, response quality, perceived benefits, and
satisfaction. Use of AI was positively associated with AI Literacy (H1:
β = 0.402; p \textless{} 0.001), while AI Literacy was positively
associated with Usability (H4: β = 0.253; p = 0.002). Usability, in
turn, had a strong direct relationship with Response Quality (H8: β =
0.508; p \textless{} 0.001).

Both Usability and Response Quality were positively associated with
Benefits. The direct association between Usability and Benefits was
moderate (H9: β = 0.208; p \textless{} 0.001), whereas Response Quality
exhibited the strongest direct relationship with Benefits in the model
(H11: β = 0.619; p \textless{} 0.001). When the indirect pathway through
Response Quality was considered, the overall association between
Usability and Benefits increased substantially (total β = 0.518).

Usability, Response Quality, and Benefits were all directly associated
with Overall Satisfaction. Benefits had the strongest direct effect
(H13: β = 0.394; p \textless{} 0.001), followed by Usability (H10: β =
0.287; p \textless{} 0.001) and Response Quality (H12: β = 0.281; p
\textless{} 0.001). However, Usability exhibited the strongest overall
association with Satisfaction (total β = 0.637), followed by Response
Quality (total β = 0.521), reflecting the additional contribution of
indirect pathways through Perceived Benefits.

Five direct relationships were not statistically supported: Use of AI →
Usability (H2: β = 0.005; p = 0.947), Use of AI → Overall Satisfaction
(H3: β = 0.004; p = 0.920), AI Literacy → Response Quality (H5: β =
0.112; p = 0.086), AI Literacy → Benefits (H6: β = 0.002; p = 0.973),
and AI Literacy → Overall Satisfaction (H7: β = 0.056; p = 0.219).
Nevertheless, the indirect and total associations reported in Table 4
indicate that prior AI use and AI literacy contribute to downstream
outcomes primarily through Usability rather than through direct paths.

\textbf{Table 4.} Structural Model Results: Path Coefficients,
Hypothesis Testing, and Associations.

{\def\LTcaptype{none} 
\begin{longtable}[]{@{}
  >{\raggedright\arraybackslash}p{(\linewidth - 14\tabcolsep) * \real{0.2515}}
  >{\raggedright\arraybackslash}p{(\linewidth - 14\tabcolsep) * \real{0.0944}}
  >{\raggedright\arraybackslash}p{(\linewidth - 14\tabcolsep) * \real{0.0942}}
  >{\raggedright\arraybackslash}p{(\linewidth - 14\tabcolsep) * \real{0.0786}}
  >{\raggedright\arraybackslash}p{(\linewidth - 14\tabcolsep) * \real{0.0935}}
  >{\raggedright\arraybackslash}p{(\linewidth - 14\tabcolsep) * \real{0.1580}}
  >{\raggedright\arraybackslash}p{(\linewidth - 14\tabcolsep) * \real{0.0629}}
  >{\raggedright\arraybackslash}p{(\linewidth - 14\tabcolsep) * \real{0.1670}}@{}}
\toprule\noalign{}
\endhead
\bottomrule\noalign{}
\endlastfoot
Path & (β) Direct & Indirect & Total & p-value & 95\% CI for total
association & VIF & Result \\
Use of AI → AI Literacy & 0.402 & 0.00 & 0.402 & \textless{} 0.001 &
{[}0.28, 0.53{]} & 1.0 & Supported (H1) \\
Use of AI → Usability & 0.005 & 0.10 & 0.105 & 0.947 & {[}0.00, 0.26{]}
& 1.2 & Not supported (H2) \\
AI Literacy → Usability & 0.253 & 0.00 & 0.253 & 0.002 & {[}0.06,
0.43{]} & 1.2 & Supported (H4) \\
AI Literacy → Response Quality & 0.112 & 0.13 & 0.242 & 0.086 & {[}0.08,
0.40{]} & 1.1 & Not supported (H5) \\
Usability → Response

Quality & 0.508 & 0.00 & 0.508 & \textless{} 0.001 & {[}0.39, 0.63{]} &
1.1 & Supported (H8) \\
AI Literacy → Benefits & 0.002 & 0.20 & 0.2 & 0.973 & {[}0.03, 0.36{]} &
1.1 & Not supported (H6) \\
Usability → Benefits & 0.208 & 0.31 & 0.518 & \textless{} 0.001 &
{[}0.40, 0.63{]} & 1.4 & Supported (H9) \\
Response Quality →

Benefits & 0.619 & 0.00 & 0.619 & \textless{} 0.001 & {[}0.46, 0.74{]} &
1.4 & Supported (H11) \\
Use of AI → Overall

Satisfaction & 0.004 & 0.11 & 0.114 & 0.920 & {[}0.00, 0.25{]} & 1.2 &
Not supported (H3) \\
AI literacy → Overall

Satisfaction & 0.056 & 0.22 & 0.276 & 0.219 & {[}0.12, 0.42{]} & 1.1 &
Not supported (H7) \\
Usability → Overall

Satisfaction & 0.287 & 0.35 & 0.637 & \textless{} 0.001 & {[}0.54,
0.72{]} & 1.3 & Supported (H10) \\
Response Quality →

Overall Satisfaction & 0.281 & 0.24 & 0.521 & \textless0.001 & {[}0.38,
0.64{]} & 2.3 & Supported (H12) \\
Benefits → Overall

Satisfaction & 0.394 & 0.0 & 0.394 & \textless0.001 & {[}0.23, 0.53{]} &
2.3 & Supported (H13) \\
\end{longtable}
}

The model showed different levels of explanatory power across the
endogenous constructs. The R² values were 0.162 for AI Literacy, 0.065
for Usability, 0.299 for Response Quality, 0.565 for Benefits, and 0.716
for Overall Satisfaction. Thus, the model explained a substantial
proportion of the variance in Benefits and Overall Satisfaction.

For Overall Satisfaction, Benefits had the largest effect size (f² =
0.237), followed by Usability (f² = 0.188) and Response Quality (f² =
0.121). AI Literacy (f² = 0.009) and Use of AI (f² \textless{} 0.001)
had negligible direct effect sizes. The Stone-Geisser Q² value of 0.696
indicated substantial in-sample predictive relevance for the primary
endogenous construct. The global goodness-of-fit (GoF) index proposed by
Tenenhaus et al. {[}32{]} was 0.483; however, consistent with current
PLS-SEM recommendations, this measure was not treated as a definitive
indicator of model fit {[}15{]}.

\includegraphics[width=4.8in,height=2.7in]{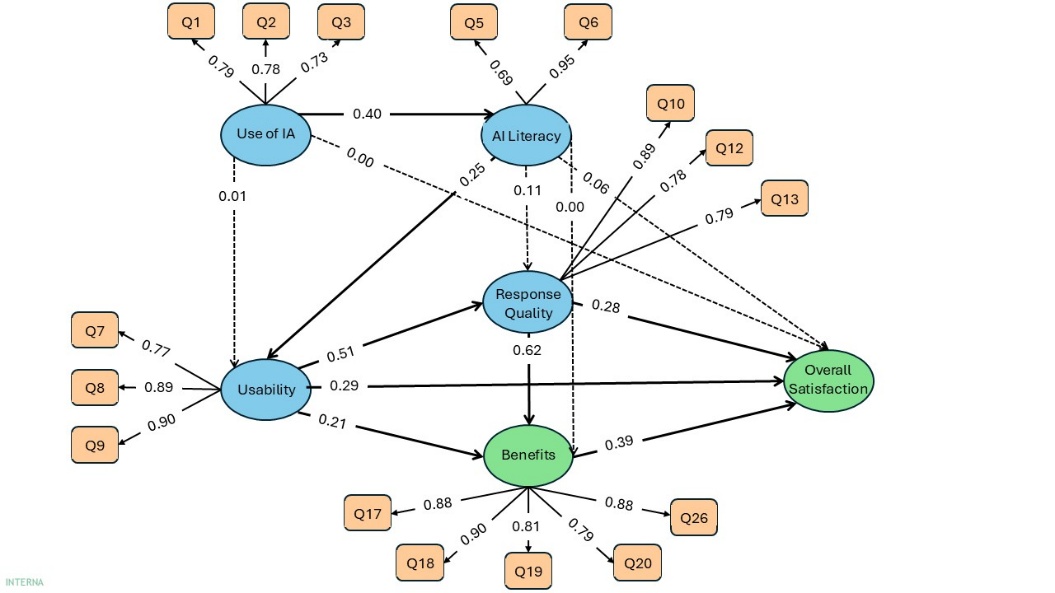}

\textbf{Fig. 1.} Structural Equation Model.~

\textbf{Table 5.} Coefficients of determination (R²) and effect sizes
(f²) for predictors of overall satisfaction.

{\def\LTcaptype{none} 
\begin{longtable}[]{@{}
  >{\raggedright\arraybackslash}p{(\linewidth - 6\tabcolsep) * \real{0.2610}}
  >{\raggedright\arraybackslash}p{(\linewidth - 6\tabcolsep) * \real{0.1205}}
  >{\raggedright\arraybackslash}p{(\linewidth - 6\tabcolsep) * \real{0.2008}}
  >{\raggedright\arraybackslash}p{(\linewidth - 6\tabcolsep) * \real{0.2008}}@{}}
\toprule\noalign{}
\endhead
\bottomrule\noalign{}
\endlastfoot
Construct & R² & Adjusted R² & f² \\
Benefits & 0.565 & 0.557 & 0.237 \\
AI Literacy & 0.162 & 0.157 & 0.009 \\
Response Quality & 0.299 & 0.291 & 0.121 \\
Usability & 0.065 & 0.055 & 0.188 \\
Overall Satisfaction & 0.716 & 0.708 & - \\
Use of AI & 0.000 & 0.000 & \textless0.001 \\
\end{longtable}
}

Overall, the structural results support a predominantly mediated model
in which prior AI experience is associated with AI literacy, AI literacy
is associated with Usability, and Usability is associated with Overall
Satisfaction both directly and indirectly through Response Quality and
Perceived Benefits.

\begin{enumerate}
\def\labelenumi{\arabic{enumi}.}
\setcounter{enumi}{4}
\item
  Discussion
\end{enumerate}

The findings indicate that users' evaluations of an enterprise
generative AI copilot are shaped by a predominantly mediated structure.
Overall Satisfaction was more closely associated with users' perceptions
of the system, particularly its usability, response quality, and
perceived benefits, than with their general familiarity with AI. This
distinction suggests that prior exposure and AI-related knowledge are
relevant mainly insofar as they help users engage effectively with
Cortex in a domain-specific work environment.

The supported and unsupported relationships among Use of AI, AI
Literacy, and Usability clarify the role of user capabilities in this
structure. Previous exposure to AI tools may help users become familiar
with conversational interaction patterns, system limitations, and
appropriate forms of reliance. However, the non-significant direct
relationship between Use of AI and Usability indicates that experience
with public AI tools does not necessarily translate into greater ease of
use in an enterprise setting. Unlike general-purpose applications,
Cortex operates with corporate knowledge bases, specialized terminology,
security constraints, and retrieval mechanisms. Consequently, the
relevance of prior experience may depend on whether the competencies
acquired through other tools can be transferred to this organizational
context {[}10, 11, 14{]}.

Within this context, AI Literacy appears to function as an enabling
capability rather than as an independent source of favorable evaluation.
Its significant relationship with Usability suggests that users who
better understand how AI systems operate may be better prepared to
formulate queries, recognize system limitations, and interpret retrieved
information. By contrast, its non-significant direct relationships with
Response Quality, Benefits, and Overall Satisfaction indicate that
knowledge about AI alone is not sufficient to produce positive
evaluations. Its relevance is better understood in terms of the
interaction capabilities it may support.

Usability occupies a central position in the model. Its strong
relationship with Response Quality suggests that users may not evaluate
the interaction process and the resulting informational output as
entirely separate dimensions. A system perceived as clear, responsive,
and easy to navigate may enable users to formulate more effective
queries and interpret the retrieved evidence more easily, which may be
reflected in more favorable assessments of its responses. In an
enterprise AI context, usability therefore extends beyond reducing
interaction effort; it is also associated with users' ability to obtain
and assess relevant information {[}8, 33{]}.

Response Quality showed the strongest direct relationship with Benefits,
indicating that perceived value is closely associated with whether the
system provides clear, relevant, traceable, and actionable information.
Usability also displayed a substantial total relationship with Benefits
because part of this association operated through Response Quality.
These results suggest that benefit realization depends on both the
interaction experience and the usefulness of the information produced. A
fluent interface alone is unlikely to generate operational value if the
retrieved content cannot be meaningfully applied to users' tasks.

The relationships with Overall Satisfaction reinforce this
interpretation. Benefits showed the strongest direct relationship with
Satisfaction, suggesting that users evaluate Cortex more favorably when
they perceive tangible improvements in their work. Usability and
Response Quality were also directly associated with Satisfaction and
displayed larger total relationships through their connections with
Benefits. Overall Satisfaction should therefore be understood primarily
as an evaluation of operational value rather than as a generalized
positive attitude toward AI. Users appear to value Cortex not simply
because it is accessible or produces fluent responses, but because it
supports knowledge retrieval and task performance in their specific work
environment {[}9, 11{]}.

The unsupported direct relationships further strengthen the mediated
interpretation. Use of AI did not directly predict Usability or
Satisfaction, and AI Literacy did not directly predict Response Quality,
Benefits, or Satisfaction. These findings should not be interpreted as
evidence that previous experience and literacy are irrelevant. Instead,
their influence appears to depend on intermediate mechanisms. Prior
experience supports literacy, literacy contributes to usability, and
usability subsequently shapes response quality, benefits, and
satisfaction. This distinction is theoretically important because it
separates users' general preparedness to engage with AI from their
evaluation of a particular enterprise system.

\begin{enumerate}
\def\labelenumi{\arabic{enumi}.}
\item
  Implications for theory and practice
\end{enumerate}

The findings provide several implications for practice. First,
organizations should approach AI literacy initiatives as a means of
improving users' ability to interact effectively with enterprise
copilots. Training programs should therefore emphasize query
formulation, interpretation of retrieved evidence, recognition of system
limitations, and appropriate verification of generated responses.

Second, system development should prioritize interaction improvements
that help users formulate effective queries, understand retrieved
evidence, navigate cited sources, and recognize when a response requires
additional verification. Usability evaluations should therefore extend
beyond interface convenience and examine whether the interaction design
enables users to obtain and assess relevant technical information
efficiently.

Third, organizations should establish continuous processes for
evaluating retrieval accuracy, source relevance, response traceability,
and knowledge-base coverage. User feedback should be connected to
content-maintenance and system-improvement workflows so that recurring
information gaps and inadequate responses can be identified and
addressed.

Fourth, future organizational evaluations should complement perceived
benefits with objective indicators, such as search-time reduction,
task-completion time, source-verification behavior, and the frequency of
successful information retrieval.

From a theoretical perspective, the results indicate that enterprise
copilot evaluation cannot be represented solely by traditional
ease-of-use and performance-expectancy relationships. The model adds AI
literacy as an enabling user capability, response quality as an
evaluation of generated and retrieved information, and benefit
realization as the mechanism connecting system interaction to overall
satisfaction. This mediated structure offers a context-specific
extension of technology acceptance research for knowledge-intensive and
safety-critical industrial environments.

\begin{enumerate}
\def\labelenumi{\arabic{enumi}.}
\setcounter{enumi}{1}
\item
  Limitations and future research
\end{enumerate}

This study has several limitations. First, its cross-sectional design
allows the estimation of theoretically specified associations but does
not establish temporal order or causal effects. Although the structural
model is consistent with the proposed theoretical sequence, alternative
directional relationships cannot be excluded.

Second, the principal constructs were measured through a single
self-report questionnaire administered at a single point in time. This
design may increase the risk of common method variance, response
consistency, and halo effects. Although the full collinearity assessment
yielded VIF values below the recommended threshold, indicating no
statistical evidence of substantial common method variance according to
this diagnostic, a statistical test alone cannot fully rule out all
method-related concerns. Consequently, the magnitude of the observed
structural relationships may have been partially influenced by shared
measurement conditions.

Third, the questionnaire was not anonymous. Although the instrument
allowed participants to report negative outcomes, limitations,
complaints, and suggestions, identifiable responses may have increased
evaluation apprehension or socially desirable responding. Accordingly,
the reported evaluations should not be interpreted as free from
organizational-context effects.

Fourth, the voluntary response rate creates a potential risk of
self-selection. The demographic and employment characteristics of
respondents were closely aligned with those of the eligible population;
however, these comparisons cannot determine whether respondents differed
from non-respondents in satisfaction or attitudes toward AI. Users with
stronger positive or negative experiences may have been more motivated
to participate.

Fifth, the model relies primarily on perceived outcomes rather than
objective performance indicators. Even so, the present results already
provide a strong empirical contribution because they move the discussion
from conceptual expectation to tested structural evidence in a real
industrial environment. Future studies should extend the model by
incorporating observed use patterns, task-level performance measures,
comparative analyses between user groups, and longitudinal follow-up to
examine whether satisfaction is stable over time or evolves with user
maturity and system refinement {[}7, 15{]}.

\begin{enumerate}
\def\labelenumi{\arabic{enumi}.}
\setcounter{enumi}{5}
\item
  Conclusion
\end{enumerate}

This paper set out to explain user satisfaction with Cortex, a
generative AI copilot deployed in well construction at Petrobras,
through a structural model linking prior use of AI, AI literacy,
usability, response quality, perceived benefits, and overall
satisfaction.

Three main conclusions emerge. First, prior experience with AI is
positively associated with AI literacy but shows no significant direct
relationships with usability or overall satisfaction. Nevertheless,
indirect relationships indicate that prior use contributes to these
outcomes through mediated pathways involving literacy and usability.
Second, response quality shows the strongest direct association with
perceived benefits whereas Usability demonstrates a substantial overall
relationship through indirect pathways. Third, perceived benefits
represent the strongest direct predictor of overall satisfaction. Taken
together, these findings suggest that, in this context, the
effectiveness of a corporate AI copilot is less associated with general
exposure to AI and more closely related to the system's ability to
deliver clear, relevant, work-applicable information {[}10, 11{]}.

The model accounted for 71.6\% of the variance in Overall Satisfaction,
indicating substantial explanatory power within the analyzed sample.
This result is notable for an organizational field study involving
latent perceptual constructs and suggests that the proposed model
captures a theoretically meaningful set of associations with user
satisfaction.

From a practical perspective, the findings suggest that successfully
scaling enterprise copilots involves more than deploying technically
capable models. It may require supporting user literacy, ensuring high
usability, maintaining response quality, and facilitating the
translation of these characteristics into perceived work-related
benefits. For Petrobras and similar organizations, a copilot may become
strategically relevant when it contributes to improved knowledge
retrieval, decision-making, and task execution within real operational
environments {[}14{]}.

\subsubsection{\texorpdfstring{\textbf{Acknowledgments.} This study is
part of an ongoing postdoctoral research program on the value and
benefits of generative AI copilots in well construction. The research is
conducted as a collaborative partnership between Petrobras and the
University of
Stavanger.}{Acknowledgments. This study is part of an ongoing postdoctoral research program on the value and benefits of generative AI copilots in well construction. The research is conducted as a collaborative partnership between Petrobras and the University of Stavanger.}}\label{acknowledgments.-this-study-is-part-of-an-ongoing-postdoctoral-research-program-on-the-value-and-benefits-of-generative-ai-copilots-in-well-construction.-the-research-is-conducted-as-a-collaborative-partnership-between-petrobras-and-the-university-of-stavanger.}

\subsubsection{\texorpdfstring{\textbf{Disclosure of Interests.} The
authors have no competing interests to declare that are relevant to the
content of this
article.}{Disclosure of Interests. The authors have no competing interests to declare that are relevant to the content of this article.}}\label{disclosure-of-interests.-the-authors-have-no-competing-interests-to-declare-that-are-relevant-to-the-content-of-this-article.}

\begin{enumerate}
\def\labelenumi{\arabic{enumi}.}
\setcounter{enumi}{6}
\item
  References
\end{enumerate}

\begin{enumerate}
\def\labelenumi{\arabic{enumi}.}
\item
  Grant, R.M.: Toward a knowledge-based theory of the firm. Strategic
  Management Journal \textbf{17}(S2), 109--122 (1996)
\item
  Reason, J.: Managing the Risks of Organizational Accidents. Ashgate,
  Aldershot (1997)
\item
  Weick, K.E., Sutcliffe, K.M.: Managing the Unexpected: Resilient
  Performance in an Age of Uncertainty, 2nd edn. Jossey-Bass, San
  Francisco (2007)
\item
  Matheus, J., Tiwari, S., Szemat, W., Amaya, D.: Revolutionizing
  real-time drilling: Leveraging large language models and
  retrieval-augmented generation for enhanced operational efficiency.
  In: Offshore Technology Conference (OTC), OTC-35742-MS, pp. 1--11.
  Houston, TX, USA (2025)
\item
  Ponomareva, D., El Droubi, N., El Jundi, O., Assaf, G., Mustapha, H.,
  Al Kindi, Z.: Domain driven methodology adopting generative AI
  application in oil and gas drilling sector. In: SPE Abu Dhabi
  International Petroleum Exhibition and Conference (ADIPEC),
  SPE-221883-MS, pp. 1--12. Abu Dhabi, UAE (2024)
\item
  Sabbagh, V.B., Lima, C.B.C., Xexéo, G.: Comparative analysis of single
  and multiagent large language model architectures for domain-specific
  tasks in well construction. SPE Journal \textbf{29}(12), 6869--6882
  (2024)
\item
  Hosseini, S., Seilani, H.: The role of agentic AI in shaping a smart
  future: A systematic review. Array \textbf{26}, Article 100399 (2025)
\item
  Davis, F.D.: Perceived usefulness, perceived ease of use, and user
  acceptance of information technology. MIS Quarterly \textbf{13}(3),
  319--340 (1989)
\item
  Venkatesh, V., Morris, M.G., Davis, G.B., Davis, F.D.: User acceptance
  of information technology: Toward a unified view. MIS Quarterly
  \textbf{27}(3), 425--478 (2003)
\item
  Ng, D.T.K., Leung, J.K.L., Chu, S.K.W., Qiao, M.S.: Conceptualizing AI
  literacy: An exploratory review. Computers and Education: Artificial
  Intelligence \textbf{2}, 100041 (2021)
\item
  Saihi, A., Ben-Daya, M., Hariga, M.: The moderating role of technology
  proficiency and academic discipline in AI-chatbot adoption within
  higher education: Insights from a PLS-SEM analysis. Education and
  Information Technologies \textbf{30}(5), 5843--5881 (2025)
\item
  Bostrom, R.P., Heinen, J.S.: MIS problems and failures: A
  socio-technical perspective. MIS Quarterly \textbf{1}(3), 17--32
  (1977)
\item
  Spender, J.C.: Making knowledge the basis of a dynamic theory of the
  firm. Strategic Management Journal \textbf{17}(Winter Issue), 45--62
  (1996)
\item
  Lee, J., Kong, D.-J., Lee, T.: Trio of human, old and new copilots:
  Collaborative accountability of human, manuals/standards, and
  artificial intelligence (AI). Organizational Dynamics \textbf{54},
  101090 (2025)
\item
  Hair, J.F., Hult, G.T.M., Ringle, C.M., Sarstedt, M., Danks, N.P.,
  Ray, S.: Partial least squares structural equation modeling (PLS-SEM)
  using R: A Workbook. Springer, Cham (2021)
\item
  Groves, R.M.: Nonresponse rates and nonresponse bias in household
  surveys.~International Journal of Public Opinion
  Quarterly~\textbf{70}(5), 646--675 (2006)
\item
  Groves, R.M., Peytcheva\textbf{,} E.: The impact of nonresponse rates
  on nonresponse bias: a meta-analysis.~Public Opinion
  Quarterly~\textbf{72}(2), 167--189 (2008)
\item
  Baruch, Y., Holtom, B.C: Survey response rate levels and trends in
  organizational research.~Human Relations~\textbf{61}(8), 1139--1160
  (2008)
\item
  Rogelberg, S.G., Stanton, J.M.: Understanding and dealing with
  organizational survey nonresponse. Organizational Research Methods
  \textbf{10}(2), 195--209 (2007)
\item
  Faul, F., Erdfelder, E., Lang, A.-G., Buchner, A.: G*Power 3: A
  flexible statistical power analysis program for the social,
  behavioral, and biomedical sciences.~Behavior Research
  Methods~\textbf{39}(2), 175-191 (2007)
\item
  Tourangeau, R., Brick, J.M., Lohr, S., Li, J.: Adaptive and responsive
  survey designs: a review and assessment.~Journal of the Royal
  Statistical Society Series A: Statistics in Society~\textbf{180}(1),
  203--223 (2017)
\item
  Fornell, C., Larcker, D.F.: Evaluating structural equation models with
  unobservable variables and measurement error. Journal of Marketing
  Research \textbf{18}(1), 39--50 (1981)
\item
  Nitzl, C., Roldan, J.L., Cepeda, G.: Mediation analysis in partial
  least squares path modeling: Helping researchers discuss more
  sophisticated models.~Industrial Management \& Data
  Systems~\textbf{116}(9), 1849--1864 (2016)
\item
  Voorhees, C.M., Brady, M.K., Calantone, R., Ramirez, E.: Discriminant
  validity testing in marketing: an analysis, causes for concern, and
  proposed remedies. Journal of the Academy of Marketing Science
  \textbf{44}(1), 119--134 (2016)
\item
  Hair, J.F., Risher, J.J., Sarstedt, M., Ringle, C.M.: When to use and
  how to report the results of PLS-SEM. European Business Review
  \textbf{31}(1), 2--24 (2019)
\item
  Fuchs, C., Diamantopoulos, A.: Using single-item measures for
  construct measurement in management research: Conceptual issues and
  application guidelines.~Die Betriebswirtschaft~\textbf{69}(2), 195
  (2009)
\item
  Rossiter, J.R.: The C-OAR-SE procedure for scale development in
  marketing.~International Journal of Research in
  Marketing~\textbf{19}(4), 305--335 (2002)
\item
  Bergkvist, L., Rossiter, J.R.: The predictive validity of
  multiple-item versus single-item measures of the same constructs.
  Journal of Marketing Research \textbf{44}(2), 175--184 (2007)
\item
  Sarstedt, M., Hair, J.F., Ringle, C.M., Thiele, K.O., Gudergan, S.P.:
  Estimation issues with PLS and CBSEM: where the bias lies!~Journal of
  Business Research~\textbf{69}(10), 3998--4010 (2016)
\item
  Hair, J.F., Hult, G.T.M., Ringle, C.M., Sarstedt, M., Thiele, K.O.:
  Mirror, mirror on the wall: A comparative evaluation of
  composite-based structural equation modeling methods. Journal of the
  Academy of Marketing Science \textbf{45}(5), 616--632 (2017)
\item
  Kock, Ned. Common method bias in PLS-SEM: A full collinearity
  assessment approach.~International Journal of e-Collaboration (ijec)
  \textbf{11}(4), 1-10 (2015)
\item
  Tenenhaus, M., Amato, S., Vinzi, V.E.: A global goodness-of-fit index
  for PLS structural equation modelling.~In: Proceedings of the XLII SIS
  Scientific Meeting, vol. 1, no. 2 (2004)
\item
  DeLone, W.H., McLean, E.R.: Information systems success: The quest for
  the dependent variable. Information Systems Research \textbf{3}(1),
  60--95 (1992)
\end{enumerate}

\begin{enumerate}
\def\labelenumi{\arabic{enumi}.}
\setcounter{enumi}{7}
\item
  Annexure

  \begin{enumerate}
  \def\labelenumii{\arabic{enumii}.}
  \item
    Questionnaire
  \end{enumerate}
\end{enumerate}

\begin{itemize}
\item
  Q1 - In my personal life (private matters), I use AI tools such as
  ChatGPT, Gemini, or Claude.
\item
  Q2 - At work, I use Microsoft Copilot chat and agents.
\item
  Q3 - At work, I use ChatPetrobras.
\item
  Q4 - At work, I use Cortex.
\item
  Q5 - I am familiar with the main failure modes of the AI technologies
  mentioned above.
\item
  Q6 - I understand the basic functioning of a RAG system.
\item
  Q7 - Cortex is easy to use, with a user‑friendly interface.
\item
  Q8 - Cortex responds in a timely manner, without excessive delays.
\item
  Q9 - Cortex works consistently and stably (I can use it successfully
  whenever I need it).
\item
  Q10 - Cortex responses are presented in a clear and well-organized
  manner.
\item
  Q11 - Cortex has difficulty retrieving the information I request.
\item
  Q12 - Cortex provides up‑to‑date information.
\item
  Q13 - Cortex correctly lists the sources for the information it
  provides.
\item
  Q14 - I verify the information provided by Cortex in the original
  sources (by clicking the provided links).
\item
  Q15 - I am able to identify situations in which Cortex provides
  incorrect information.
\item
  Q16 - Has the use of Cortex contributed to any of the events below?
  (Select all that apply: Rework, Time waste, Technical error,
  Inadequate decision, No negative impact observed)
\item
  Q17 - Cortex enables me to complete my tasks more quickly.
\item
  Q18 - Cortex enables me to complete my tasks with higher quality.
\item
  Q19 - Cortex contributes to increasing the safety of Petrobras
  operations.
\item
  Q20 - Cortex enables me to find data that I would have difficulty
  locating on my own.
\item
  Q21 - For which activities do you use Cortex? (Select all that apply:
  Information search, Explanation of technical concepts, Decision‑making
  support, Text review or generation, Data analysis or logic, Other)
\item
  Q22 - Please provide details about the activities for which you have
  used Cortex. For example, in which processes within your department
  have you applied it?
\item
  Q23 - Did Cortex significantly reduce the time required for any
  specific activity you perform? What is the approximate estimated
  execution time with and without Cortex?
\item
  Q24 - Do you have any specific workflow that you believe could be
  effectively performed by AI?
\item
  Q25 - I am satisfied with Cortex overall quality.
\item
  Q26 - Using Cortex delivers real gains for my activities.
\item
  Q27 - General comments (strengths, weaknesses, suggestions,
  complaints).
\end{itemize}

\end{document}